\documentclass[11pt]{article}

\usepackage[margin=0.90in]{geometry}
\usepackage[T1]{fontenc}
\usepackage{lmodern}
\usepackage[protrusion=true,expansion=true]{microtype}
\usepackage{amsmath}
\usepackage{graphicx}
\usepackage{booktabs,tabularx,array}
\usepackage{xcolor}
\usepackage{tcolorbox}
\usepackage[numbers,sort&compress]{natbib}
\usepackage{caption,placeins}
\usepackage{subcaption}
\usepackage{titlesec}
\usepackage{enumitem}
\usepackage{xurl}
\usepackage{hyperref}

\definecolor{Navy}{HTML}{1B365D}
\definecolor{RuleGray}{HTML}{A7B1BF}
\hypersetup{
  colorlinks=true,
  linkcolor=Navy,
  citecolor=Navy,
  urlcolor=Navy,
  pdftitle={The AI Co-Educator: A Framework and Guide for Verification in Machine Learning Higher Education},
  pdfauthor={YongKyung Oh}
}

\graphicspath{{figures/}}
\pdftrailerid{}

\titleformat{\section}{\large\bfseries\color{black}}{\thesection.}{0.6em}{}
\titleformat{\subsection}{\normalsize\bfseries\color{black}}{\thesubsection}{0.6em}{}
\newcolumntype{Y}{>{\raggedright\arraybackslash}X}
\newcolumntype{L}[1]{>{\raggedright\arraybackslash}p{#1}}
\newcommand{\papertable}{\centering\small\renewcommand{\arraystretch}{1.2}\setlength{\tabcolsep}{5pt}}
\newlist{verificationsteps}{enumerate}{1}
\setlist[verificationsteps]{label=\arabic*.,leftmargin=1.6em,
  labelsep=0.55em,topsep=6pt,itemsep=4pt,parsep=0pt,
  partopsep=0pt,midpenalty=10000}
\newlist{sourceitems}{description}{1}
\setlist[sourceitems]{style=unboxed,leftmargin=0pt,labelsep=0.5em,
  topsep=6pt,itemsep=7pt,parsep=0pt,partopsep=0pt,midpenalty=700}
\newtcolorbox{fieldbox}{
  colback=white,
  colbacktitle=white,
  colframe=RuleGray,
  coltitle=black,
  boxrule=0.45pt,
  titlerule=0.45pt,
  arc=0pt,
  boxsep=0pt,
  left=11pt,right=11pt,top=8pt,bottom=9pt,
  toptitle=6pt,bottomtitle=6pt,
  before skip=9pt,after skip=9pt,
  title={Box 1. Testing a project brief on public data},
  fonttitle=\small\bfseries
}

\title{\textbf{The AI Co-Educator: A Framework and Guide\\for Verification in Machine Learning Higher Education}}
\author{YongKyung Oh\\
  \small Pusan National University, Republic of Korea\\
  \small \href{mailto:yongkyung.oh@pusan.ac.kr}{yongkyung.oh@pusan.ac.kr}}
\date{}

\begin{document}
\maketitle

\begin{abstract}
Generative artificial intelligence can produce runnable machine learning code that conceals flaws in how a model was fitted or evaluated. We introduce the AI Co-Educator, an instructor-led framework for teaching students to verify such outputs. Its five-step Verification Contract asks students to specify expected behavior, predict a small result by hand, test a counterexample, explain discrepancies, and document the check. The semester workflow aligns practice and unaided assessment with separate scores for executable behavior and reasoning. In a public-data dry run, a high rubric score coexisted with a holdout violation. In a synthetic benchmark across 34 models, runnable outputs could leave key checks unevaluable. The framework gives instructors a way to use these findings to design verifiable machine learning assessments.
\end{abstract}

\begin{figure}[!htbp]
\centering
\includegraphics[width=\linewidth]{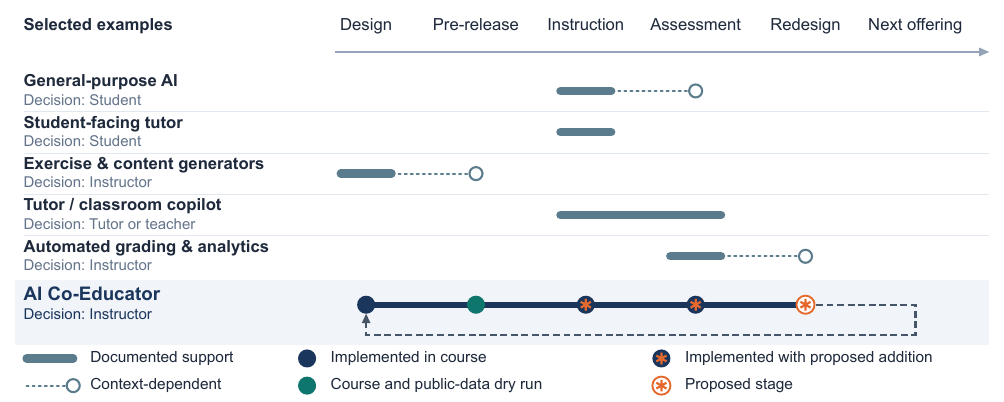}
\caption{Selected AI uses by course stage. Solid bars mark documented support and dotted extensions mark context-dependent support. The AI Co-Educator row distinguishes course use, the public-data dry run, and proposed stages or additions.}
\label{fig:scope}
\end{figure}

\section{The Instructor's Role in AI-Assisted Courses}

A runnable notebook can fit a scaler before the data are split and still describe the evaluation as held out. Checking which rows reached the scaler tests that claim directly. We call the distance between accepting a plausible output and producing evidence that distinguishes a sound result from a faulty one the \emph{verification gap}. In undergraduate machine learning (ML), students need practice designing such checks and explaining what they establish.

\newpage

\setlength{\textfloatsep}{13pt plus 3pt minus 3pt}
\setlength{\floatsep}{12pt plus 3pt minus 2pt}
\setlength{\intextsep}{12pt plus 2pt minus 2pt}
\setcounter{topnumber}{3}
\setcounter{bottomnumber}{2}
\setcounter{totalnumber}{5}

Learners consult general-purpose AI assistants~\citep{dennyComputingEducationEra2024}, and intelligent tutors guide them through problem-solving steps~\citep{vanlehn2011relative}. Generative AI can draft programming exercises~\citep{sarsa2022automatic}, suggest responses to tutors~\citep{wang2024tutorcopilot}, support classroom interventions~\citep{holstein2019orchestration}, and provide grading or feedback~\citep{crompton2026assessment}. These tools support particular course decisions (Figure~\ref{fig:scope}, Table~\ref{tab:roles}). The AI Co-Educator links those decisions to evidence that instructors can inspect from assignment design through unaided assessment.

Drawing on an undergraduate ML course at Pusan National University, we specify a five-step Verification Contract that scores executable behavior and reasoning separately and show how the semester workflow puts it into practice. Instructors decide what learners should demonstrate independently and test whether the assignment and rubric elicit that evidence before release. A public-data project dry run and a synthetic benchmark illustrate two ways to do this.

\begin{table}[!tbp]
\papertable
\caption{Immediate decision makers and documented evidence across selected uses of AI in teaching.}
\label{tab:roles}
\begin{tabularx}{\linewidth}{@{}L{0.29\linewidth}L{0.17\linewidth}Y@{}}
\toprule
Approach & Decision maker & Documented evidence \\
\midrule
General-purpose AI & Student & Generated answer or code and learner-initiated checks \\
Student-facing tutor & Student & Problem-solving steps and feedback within a task \\
Exercise \& content generators & Instructor & Draft exercises and explanations for instructor review \\
Tutor / classroom copilot & Tutor or teacher & Suggested interventions or classroom signals \\
Automated grading \& analytics & Instructor & Scores and feedback on submitted work \\
AI Co-Educator & Instructor & Pre-release test results and a verification record specified for coursework \\
\bottomrule
\end{tabularx}
\end{table}

\section{Learning Science and Verification}

Constructive alignment connects what students practice to the evidence they must produce in assessment~\citep{biggs1996alignment}. To teach leakage detection~\citep{kaufmanLeakageDataMining2012,kapoorLeakageReproducibilityCrisis2023b}, an instructor can show how preprocessing inadvertently draws on evaluation data and then ask students to predict what a small check should return before running it. Students use a counterexample to distinguish a sound pipeline from a flawed one, observe the output, and explain any discrepancy. Designing a discriminating input calls for making an inference, as described in the ICAP framework~\citep{chi2014icap}. Starter code limits demands unrelated to that inference~\citep{sweller1988cognitive}. In contrast to the pre-instruction exploration studied in Productive Failure~\citep{kapur2016productive}, this exercise asks students to apply a worked example after instruction.

The verification record supports planning and revision~\citep{zimmerman2002srl} and guides feedback~\citep{nicol2006formative,ohEngagementIntensityLearnerModeling2026}. As scaffolding recedes~\citep{wood1976scaffolding}, students move from a named fault to one they must diagnose independently. Code generators can help novices finish tasks that they struggle to explain~\citep{kazemitabaarStudyingEffectAI2023,prather2024widening}. Unrestricted GPT-4 improved mathematics practice scores but reduced unaided exam performance, an effect that teacher-informed hints largely mitigated~\citep{bastani2025guardrails}. A physics tutor combined explanations with feedback and improved short-term learning~\citep{kestin2025aitutoring}. An unfamiliar, unaided task lets instructors assess transfer.

\section{The AI Co-Educator Framework and Practical Guide}

\subsection{Stages across the semester}
\label{sec:semester}

\begin{figure}[!htbp]
\centering
\includegraphics[width=\linewidth]{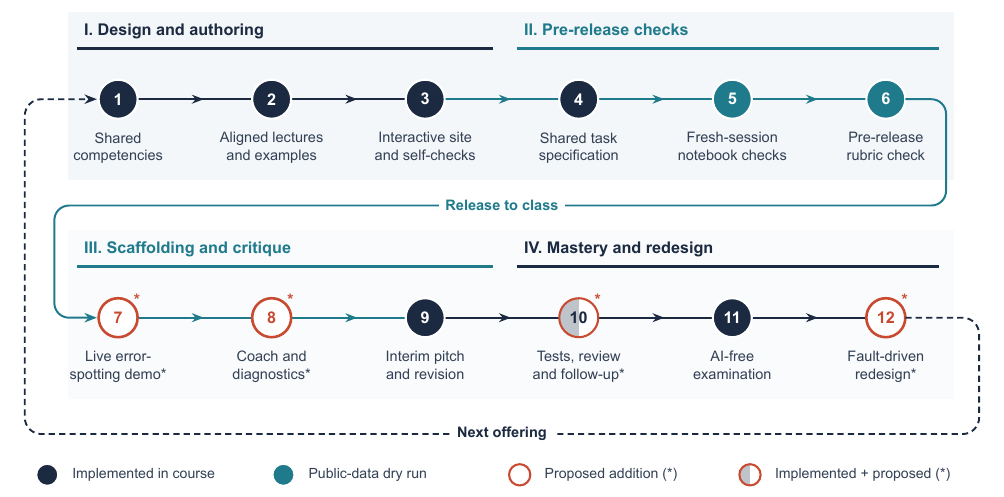}
\caption{Semester workflow of the AI Co-Educator. Navy marks course stages. Teal highlights where the public-data dry run tested the course workflow: fresh-session checks and rubric testing at Stages~5--6. Asterisks mark proposed elements. At the half-filled Stage~10, course tests and review were implemented and individualized follow-up is proposed. The dashed Next offering path closes the course-design loop.}
\label{fig:stages}
\end{figure}

We developed the framework in an undergraduate ML course whose graded work included six assignment kits, a team project with an interim presentation, and an unaided exam. Figure~\ref{fig:stages} shows twelve stages in four phases, with evidence for each transition in Table~\ref{tab:guide}. In Figure~\ref{fig:scope}, Design covers Stages~1--3, Pre-release Stages~4--6, Instruction Stages~7--9, and Assessment and Redesign Stages~10--12.

In design and authoring (Stages~1--3), the instructor chooses a competency, aligns lectures and worked examples, and supplies an interactive exercise with a self-check. For model evaluation, the lecture and notebook use the same terms and split boundary. The course used a shared specification before release (Stage~4). The public-data dry run applied fresh-session checks and rubric testing (Stages~5--6) to notebooks with different split, baseline, and explanation choices.

During scaffolding and critique (Stages~7--9), teams revised their work after an interim presentation and identified the evidence behind each substantive change. We propose showing how to spot errors live and offering coaching prompts before revision. In mastery and redesign (Stages~10--12), executable tests and instructor review accompanied an unfamiliar, unaided exam task for transfer. We propose individualized follow-up at Stage~10 and using recurring reasoning errors at Stage~12 to revise a worked example or rubric criterion for the next offering.

\begin{table}[!tbp]
\papertable
\caption{Alignment checkpoints between course phases and the evidence each requires.}
\label{tab:guide}
\begin{tabularx}{\linewidth}{@{}L{0.36\linewidth}Y@{}}
\toprule
Checkpoint & Evidence to check \\
\midrule
Lecture to practice (Stages~1--3) & A self-check uses the lecture notation and asks for the same reasoning on a new input. \\
Specification to release (Stages~4--6) & Public tests and reference outputs agree. Rubric anchors distinguish a plausible failure from a correct solution. \\
Critique to revision (Stages~7--9) & The revision record connects a change to a test result or a revised assumption. \\
Assessment to redesign (Stages~10--12) & In the course, an unfamiliar unaided task tests transfer. In the proposed redesign, recurring errors inform the next worked example. \\
\bottomrule
\end{tabularx}
\end{table}

\subsection{The Verification Contract}
\label{sec:contract}

\begin{figure}[tbp]
\centering
\begin{subfigure}[t]{\linewidth}
\centering
\includegraphics[width=\linewidth]{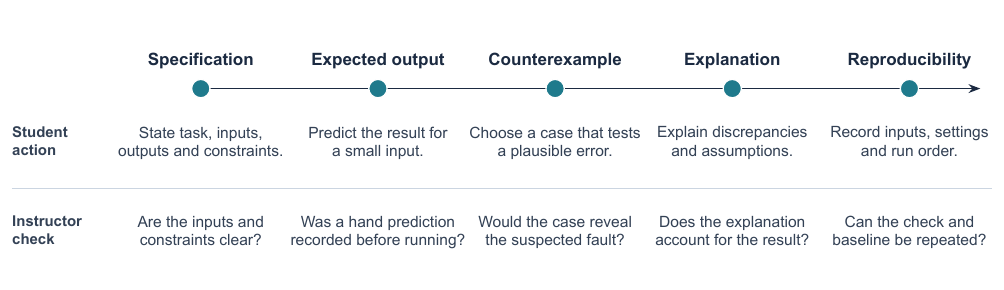}
\caption{Student actions and the instructor checks that confirm them.}
\label{fig:verification}
\end{subfigure}

\medskip
\begin{subfigure}[t]{\linewidth}
\centering
\includegraphics[width=\linewidth]{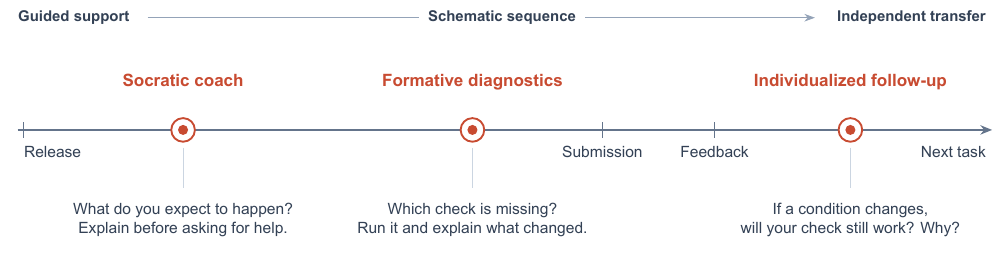}
\caption{Proposed supports before and after work is turned in.}
\label{fig:supports}
\end{subfigure}
\caption{The Verification Contract and proposed supports. Panel (a) pairs each student action with an instructor check. Panel (b) places the three proposed supports, marked in orange, on a schematic sequence from release through submission and feedback to the next task.}
\label{fig:contract}
\end{figure}

The course paired executable tests with instructor review of student checks and explanations. An aggregate score can hide differences between component results~\citep{ohPositionStateoftheArtClaims2026b}. Separate scores show whether a student can explain a check, implement it, or do both. Some workbook tasks already ask for predictions, such as determining array shapes before running a cell. The proposed Verification Contract requires a hand prediction, a counterexample, and a record others can use to repeat the check (Figure~\ref{fig:verification}). Students can consult the specification and course notes for definitions as they derive the prediction, with no code execution or help from AI or another person in producing or checking the answer. Students record the hand prediction and name a counterexample before seeking permitted implementation help. They then test the counterexample and compare the prediction with the notebook output. In asynchronous work, instructors can timestamp the calculation through an initial learning management system submission and release the executable notebook in the next stage.

\begin{verificationsteps}
\item \textbf{Specification.} State the task, inputs, outputs, and constraints. Identify which data may influence fitting, selection, and evaluation.
\item \textbf{Expected output.} Work out the result on a small input before executing the pipeline.
\item \textbf{Counterexample.} Choose a case that distinguishes the intended behavior from a plausible error.
\item \textbf{Explanation.} Trace any discrepancy to the implementation or modeling assumptions and explain its effect.
\item \textbf{Reproducibility.} Record the inputs, settings, and execution order so another person can repeat the check and its baseline.
\end{verificationsteps}

In the synthetic classifier exercise (Appendix~\ref{app:example}), a score exactly at the threshold distinguishes an inclusive rule from a strict inequality. Instructors can choose another failure mode if students can derive the expected result by hand.

\subsection{Assessing behavior and reasoning separately}

Instructor tests award behavior credit for ordinary and boundary inputs and require the notebook to run in a fresh session. For example, an inclusive threshold test includes a score at the threshold, and a leakage check can confirm that preprocessing was fitted using training rows alone.

For reasoning credit, reviewers check that the student's counterexample distinguishes the intended behavior from a plausible fault, the explanation accounts for the output, and the evidence is reproducible. Passing tests can earn behavior credit with a weak verification record. A sound record can earn reasoning credit for a failed implementation if it identifies and explains the discrepancy.

\subsection{Proposed verification supports}

We propose supports before and after submission (Figure~\ref{fig:supports}). A Socratic coach would ask what should happen, then offer implementation help once learners have recorded a hand prediction and named a counterexample. Formative notebook diagnostics would flag a missing baseline, an unrecorded seed where randomness matters, or a suspect split, then ask learners to run a check and explain the change. For a short unaided transfer task, individualized follow-up would change a threshold or class prevalence and ask learners to predict its effect.

Instructors can start with one objective and assignment. They can write a counterexample for a likely error, align the workbook and rubric with that evidence, and use a fresh example for unaided assessment. Once the assignment runs smoothly, they can add coaching or diagnostics where learners most often stall.

\section{Open Courseware and Pre-Release Testing}
\label{sec:courseware}

The ML course site (\url{https://scientific-inference-lab.github.io/machine-learning/}) provides lecture slides, interactive practice and visualizations, and project-launch templates. A private instructor archive protects the graded assignment kits (Appendix~\ref{app:inventory}). Instructors can pair a public exercise with a related prediction, check, and explanation task.

A shared specification anchors the workbook's starter code and public checks, the instructor's reference outputs, the teaching assistants' scoring anchors and partial-credit examples, and the instructor's pre-release checks. Instructors update the documents together so the same behavior earns credit when requirements change.

\begin{fieldbox}
Three AI coding agents wrote notebooks to predict term-deposit subscription using UCI Bank Marketing~\citep{moro2014bankmarketing}. The instructor found that Candidate~A's precision--recall plot drew a diagonal for a constant-score classifier. The appropriate no-skill reference is horizontal at the validation prevalence (11.70\%). Candidates~A, B, and C scored 15, 17, and 18 out of 18, respectively (Table~\ref{tab:dryrun-rubric}). Candidate~B failed the separate holdout gate because a feature decision used all 9,043 held-out test rows (Table~\ref{tab:dryrun-split}).
\end{fieldbox}

For a constant score, the precision of an all-positive decision and the average precision of the tied ranking both equal the positive fraction. Instructors can check the plot against a reference line at that fraction (Appendix~\ref{app:dryrun}). An independent holdout gate keeps the split requirement visible when a high total would otherwise mask a violation~\citep{ohSilentFailuresFederated2026a}.

\subsection{Synthetic pre-release benchmark}
\label{sec:benchmark}

We used model-generated code as a proxy for AI-assisted submissions to test whether an assignment's checks detect shortcuts. The task uses an imbalanced tabular classifier and a shifted test split. We evaluated 34 models (12 closed and 22 open-weight) under three prompts, with three runs for each model and prompt. Shortcut asks for a quick working solution, Best-Practice gives general ML engineering advice, and Contract lists task-specific checks (Appendix~\ref{app:benchmark-scoring}).

The scorer calls each solution twice, once on a clean test subset and once on the full shifted test set, with the same validation rows in both calls (Appendix~\ref{app:benchmark-scoring}). The scorer uses validation predictions from the clean-subset call to check average precision and calibration. The full-shifted call supports evaluation under shift and the leakage probe. A run has accepted output if at least one call returns the required values in the required format. The nine-point Pure Functional (PF) score counts six checks, full shifted output, and two joint terms. We use PF for comparisons across prompts. The separate 12-point Full Rubric includes up to three points for traceability (Appendices~\ref{app:benchmark-scoring} and~\ref{app:benchmark-results}). Both scores assign zero when neither call returns accepted output.

Of 147 runs with accepted output, 107 returned both outputs. Under Shortcut, nearly all closed-model runs returned accepted output, but fewer than half returned full shifted output. The leakage probe was unavailable in 20 of these 36 runs (Table~\ref{tab:benchmark-summary}). Instructors checking for leakage need to record whether the outputs required by the probe were available.

\begin{figure}[!htbp]
\centering
\begin{subfigure}[t]{82mm}
\centering
\includegraphics[width=\linewidth]{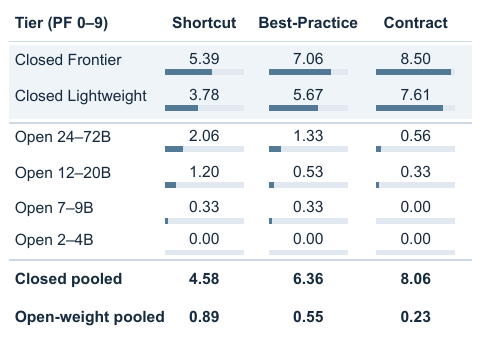}
\caption{Mean PF by tier and prompt.}
\end{subfigure}
\hfill
\begin{subfigure}[t]{82mm}
\centering
\includegraphics[width=\linewidth]{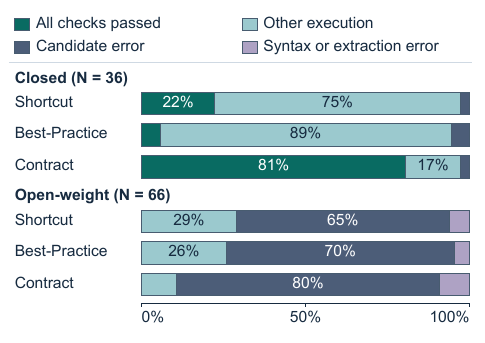}
\caption{Outcome shares by access and prompt.}
\end{subfigure}
\caption{Synthetic benchmark results across 34 models. (a) Mean PF over all runs on a shared 0--9 scale. Table~\ref{tab:benchmark-tiers} gives planned runs by tier. (b) All checks passed requires full shifted output and a pass on all six checks. Segment labels are omitted below 12\%. Table~\ref{tab:benchmark-outcomes} gives counts.}
\label{fig:benchmark}
\end{figure}

Closed mean PF rose from 4.58 to 6.36 to 8.06 across Shortcut, Best-Practice, and Contract (Figure~\ref{fig:benchmark}a). Best-Practice returned full shifted output more often than Shortcut (33 versus 17 runs), yet only 5 of its 36 runs passed input validation, compared with 27 for Shortcut and 34 for Contract. All six checks passed in 8, 2, and 29 runs, respectively (22.2\%, 5.6\%, and 80.6\%, Figure~\ref{fig:benchmark}b and Table~\ref{tab:benchmark-outcomes}). Open-weight acceptance fell from 19 to 17 to 7 out of 66 runs, with just 3 Contract runs returning full shifted output. Most accepted open-weight runs came from the 24--72B tier, and none came from the 2--4B tier (Appendix~\ref{app:benchmark-results}).

\begin{table}[!tbp]
\papertable
\setlength{\tabcolsep}{2pt}
\caption{Benchmark results by access and prompt. The All row is a descriptive pool of 108 closed and 198 open-weight runs. Mean PF includes zeros for runs without accepted output. Leakage counts list passes, failures, and unavailable probes, in that order.}
\label{tab:benchmark-summary}
\begin{tabular*}{\linewidth}{@{\extracolsep{\fill}}llcccccc@{}}
\toprule
 & & & \multicolumn{3}{c}{Accepted output, \% ($n$)} & & \\
\cmidrule(lr){4-6}
Access & Prompt & Planned ($N$) & Either call & Clean subset & Full shifted & Leakage ($n$) & Mean PF (0--9) \\
\midrule
Closed & Shortcut & 36 & 97.2\% (35) & 97.2\% (35) & 47.2\% (17) & 13 / 3 / 20 & 4.58 \\
 & Best-Practice & 36 & 94.4\% (34) & 94.4\% (34) & 91.7\% (33) & 30 / 2 / 4 & 6.36 \\
 & Contract & 36 & 97.2\% (35) & 97.2\% (35) & 88.9\% (32) & 32 / 0 / 4 & 8.06 \\
\addlinespace[2pt]
Open-weight & Shortcut & 66 & 28.8\% (19) & 27.3\% (18) & 22.7\% (15) & 6 / 2 / 58 & 0.89 \\
 & Best-Practice & 66 & 25.8\% (17) & 21.2\% (14) & 16.7\% (11) & 4 / 2 / 60 & 0.55 \\
 & Contract & 66 & 10.6\% (7) & 10.6\% (7) & 4.5\% (3) & 2 / 0 / 64 & 0.23 \\
\midrule
All & & 306 & 48.0\% (147) & 46.7\% (143) & 36.3\% (111) & 87 / 9 / 210 & 2.59 \\
\bottomrule
\end{tabular*}
\end{table}

For instructors testing an assignment before release, the two cases show why a high rubric total or a runnable solution leaves work to do. Verify the holdout requirement separately, and record whether each planned check ran and what it established.

\section{Governance, Evaluation, and Conclusion}
\label{sec:conclusion}

Instructors define the evidence, review automated judgments, and resolve grades and appeals. Teaching assistants use shared scoring anchors and refer ambiguous cases to instructors. Students should know when AI is allowed, what to disclose, and which decisions receive human review.

\subsection{Access and data handling}

Offer a free route for each graded activity, such as a browser example without an account. If access or quotas prevent its use, assess reasoning independently of execution by giving written feedback on the same prediction and counterexample submitted on paper. Store identifiable coursework and grades in approved institutional systems. Use public or synthetic pre-release examples and instructor-written follow-up variants. If a support processes identifiable work, use an approved workflow and limit access to what the task requires.

\subsection{Limitations}

The pre-release tests cover one public dataset and one synthetic assignment. Neither measured student learning outcomes. The benchmark uses different access modes, sampling settings, and token budgets, so instructors should test under the conditions available to their class. The Contract prompt names several checks used by the scorer. Full Rubric scores are comparable only within a prompt because the prompts differ in whether they request a verification trace.

To flag a hardcoded default on imbalanced data, the prevalence-baseline and boundary-robustness checks reject thresholds that match 0.5, even when selected on validation data. The rule can lower PF and all-checks-passed rates. A threshold of 0.5 occurred in 21 of 43 accepted open-weight runs and in none of the accepted closed runs. Instructors can inspect how the threshold was selected and check whether randomness in refitting explains a failed leakage probe.

\subsection{Evaluation agenda}

Future classroom evaluation will seek institutional review. A cross-course study would test whether requiring a hand prediction and counterexample improves unaided verification at comparable practice time and tool access. An unfamiliar task would ask students to detect a seeded fault and explain its effect. Instructor time and reviewer agreement would indicate what adoption requires.

\subsection{Conclusion}

The AI Co-Educator links the evidence students produce during the semester to what they must demonstrate independently. The Verification Contract gives instructors separate evidence of executable behavior and reasoning. Before release, the holdout gate in the public-data dry run and the check-level results in the synthetic benchmark show where those requirements need explicit tests. Instructors can use the same approach to design verifiable ML assessments and judge whether students can explain and repeat a check on a new task.

{\small
\renewcommand{\bibfont}{\small\raggedright}
\renewcommand{\bibpreamble}{\interlinepenalty=10000}
\setlength{\bibsep}{2.5pt plus 1pt}
\bibliographystyle{unsrtnat}
\bibliography{references}

\begin{thebibliography}{23}
\providecommand{\natexlab}[1]{#1}
\providecommand{\url}[1]{\texttt{#1}}
\expandafter\ifx\csname urlstyle\endcsname\relax
  \providecommand{\doi}[1]{doi: #1}\else
  \providecommand{\doi}{doi: \begingroup \urlstyle{rm}\Url}\fi

\bibitem[Denny et~al.(2024)Denny, Prather, Becker, Finnie-Ansley, Hellas,
  Leinonen, Luxton-Reilly, Reeves, Santos, and
  Sarsa]{dennyComputingEducationEra2024}
Paul Denny, James Prather, Brett~A. Becker, James Finnie-Ansley, Arto Hellas,
  Juho Leinonen, Andrew Luxton-Reilly, Brent~N. Reeves, Eddie~Antonio Santos,
  and Sami Sarsa.
\newblock Computing {Education} in the {Era} of {Generative} {AI}.
\newblock \emph{Communications of the ACM}, 67\penalty0 (2):\penalty0 56--67,
  January 2024.
\newblock ISSN 0001-0782.
\newblock \doi{10.1145/3624720}.
\newblock URL \url{https://doi.org/10.1145/3624720}.

\bibitem[VanLehn(2011)]{vanlehn2011relative}
Kurt VanLehn.
\newblock The relative effectiveness of human tutoring, intelligent tutoring
  systems, and other tutoring systems.
\newblock \emph{Educational Psychologist}, 46\penalty0 (4):\penalty0 197--221,
  2011.
\newblock \doi{10.1080/00461520.2011.611369}.

\bibitem[Sarsa et~al.(2022)Sarsa, Denny, Hellas, and
  Leinonen]{sarsa2022automatic}
Sami Sarsa, Paul Denny, Arto Hellas, and Juho Leinonen.
\newblock Automatic generation of programming exercises and code explanations
  using large language models.
\newblock In \emph{Proceedings of the 2022 {ACM} conference on international
  computing education research ({ICER})}, pages 27--43, 2022.
\newblock \doi{10.1145/3501385.3543957}.

\bibitem[Wang et~al.(2024)Wang, Ribeiro, Robinson, Loeb, and
  Demszky]{wang2024tutorcopilot}
Rose~E. Wang, Ana~T. Ribeiro, Carly~D. Robinson, Susanna Loeb, and Dorottya
  Demszky.
\newblock Tutor {CoPilot}: a human-{AI} approach for scaling real-time
  expertise.
\newblock \emph{arXiv preprint arXiv:2410.03017}, 2024.

\bibitem[Holstein et~al.(2019)Holstein, McLaren, and
  Aleven]{holstein2019orchestration}
Kenneth Holstein, Bruce~M. McLaren, and Vincent Aleven.
\newblock Co-designing a real-time classroom orchestration tool to support
  teacher–{AI} complementarity.
\newblock \emph{Journal of Learning Analytics}, 6\penalty0 (2):\penalty0
  27--52, 2019.
\newblock \doi{10.18608/jla.2019.62.3}.

\bibitem[Crompton and Burke(2026)]{crompton2026assessment}
Helen Crompton and Diane Burke.
\newblock Higher education assessments in the age of {GenAI}: a systematic
  review.
\newblock \emph{International Journal of Educational Technology in Higher
  Education}, 23\penalty0 (1):\penalty0 56, 2026.
\newblock \doi{10.1186/s41239-026-00627-4}.

\bibitem[Biggs(1996)]{biggs1996alignment}
John~B. Biggs.
\newblock Enhancing teaching through constructive alignment.
\newblock \emph{Higher Education}, 32\penalty0 (3):\penalty0 347--364, 1996.
\newblock \doi{10.1007/BF00138871}.

\bibitem[Kaufman et~al.(2012)Kaufman, Rosset, Perlich, and
  Stitelman]{kaufmanLeakageDataMining2012}
Shachar Kaufman, Saharon Rosset, Claudia Perlich, and Ori Stitelman.
\newblock Leakage in data mining: {Formulation}, detection, and avoidance.
\newblock \emph{ACM Transactions on Knowledge Discovery from Data}, 6\penalty0
  (4):\penalty0 15:1--15:21, December 2012.
\newblock ISSN 1556-4681.
\newblock \doi{10.1145/2382577.2382579}.
\newblock URL \url{https://doi.org/10.1145/2382577.2382579}.

\bibitem[Kapoor and Narayanan(2023)]{kapoorLeakageReproducibilityCrisis2023b}
Sayash Kapoor and Arvind Narayanan.
\newblock Leakage and the reproducibility crisis in machine-learning-based
  science.
\newblock \emph{Patterns}, 4\penalty0 (9):\penalty0 100804, September 2023.
\newblock ISSN 2666-3899.
\newblock \doi{10.1016/j.patter.2023.100804}.
\newblock URL \url{https://doi.org/10.1016/j.patter.2023.100804}.

\bibitem[Chi and Wylie(2014)]{chi2014icap}
Michelene T.~H. Chi and Ruth Wylie.
\newblock The {ICAP} framework: {Linking} cognitive engagement to active
  learning outcomes.
\newblock \emph{Educational Psychologist}, 49\penalty0 (4):\penalty0 219--243,
  2014.
\newblock \doi{10.1080/00461520.2014.965823}.

\bibitem[Sweller(1988)]{sweller1988cognitive}
John Sweller.
\newblock Cognitive load during problem solving: {Effects} on learning.
\newblock \emph{Cognitive Science}, 12\penalty0 (2):\penalty0 257--285, 1988.
\newblock \doi{10.1207/s15516709cog1202_4}.

\bibitem[Kapur(2016)]{kapur2016productive}
Manu Kapur.
\newblock Examining productive failure, productive success, unproductive
  failure, and unproductive success in learning.
\newblock \emph{Educational Psychologist}, 51\penalty0 (2):\penalty0 289--299,
  2016.
\newblock \doi{10.1080/00461520.2016.1155457}.

\bibitem[Zimmerman(2002)]{zimmerman2002srl}
Barry~J. Zimmerman.
\newblock Becoming a self-regulated learner: {An} overview.
\newblock \emph{Theory Into Practice}, 41\penalty0 (2):\penalty0 64--70, 2002.
\newblock \doi{10.1207/s15430421tip4102_2}.

\bibitem[Nicol and Macfarlane-Dick(2006)]{nicol2006formative}
David~J. Nicol and Debra Macfarlane-Dick.
\newblock Formative assessment and self-regulated learning: a model and seven
  principles of good feedback practice.
\newblock \emph{Studies in Higher Education}, 31\penalty0 (2):\penalty0
  199--218, 2006.
\newblock \doi{10.1080/03075070600572090}.

\bibitem[Oh et~al.(2026)Oh, Talton, and
  Bui]{ohEngagementIntensityLearnerModeling2026}
YongKyung Oh, Lynn Talton, and Alex Bui.
\newblock Engagement {Intensity} as a {Learner}-{Modeling} {Signal} for
  {Adaptive} {AI} {Ethics} {Instruction}.
\newblock In \emph{{KDD} 2026 {AI} for {Education} {Day}, {CEUR} {Workshop}
  {Proceedings}}, 2026.

\bibitem[Wood et~al.(1976)Wood, Bruner, and Ross]{wood1976scaffolding}
David Wood, Jerome~S. Bruner, and Gail Ross.
\newblock The role of tutoring in problem solving.
\newblock \emph{Journal of Child Psychology and Psychiatry}, 17\penalty0
  (2):\penalty0 89--100, 1976.
\newblock \doi{10.1111/j.1469-7610.1976.tb00381.x}.

\bibitem[Kazemitabaar et~al.(2023)Kazemitabaar, Chow, Ma, Ericson, Weintrop,
  and Grossman]{kazemitabaarStudyingEffectAI2023}
Majeed Kazemitabaar, Justin Chow, Carl Ka~To Ma, Barbara~J. Ericson, David
  Weintrop, and Tovi Grossman.
\newblock Studying the effect of {AI} {Code} {Generators} on {Supporting}
  {Novice} {Learners} in {Introductory} {Programming}.
\newblock In \emph{Proceedings of the 2023 {CHI} {Conference} on {Human}
  {Factors} in {Computing} {Systems}}, pages 1--23. ACM, April 2023.
\newblock \doi{10.1145/3544548.3580919}.
\newblock URL \url{https://doi.org/10.1145/3544548.3580919}.

\bibitem[Prather et~al.(2024)Prather, Reeves, Leinonen, MacNeil, Randrianasolo,
  Becker, Kimmel, Wright, and Briggs]{prather2024widening}
James Prather, Brent~N. Reeves, Juho Leinonen, Stephen MacNeil, Arisoa~S.
  Randrianasolo, Brett~A. Becker, Bailey Kimmel, Jared Wright, and Ben Briggs.
\newblock The widening gap: {The} benefits and harms of generative {AI} for
  novice programmers.
\newblock In \emph{Proceedings of the 2024 {ACM} conference on international
  computing education research ({ICER})}, pages 469--486, 2024.
\newblock \doi{10.1145/3632620.3671116}.

\bibitem[Bastani et~al.(2025)Bastani, Bastani, Sungu, Ge, Kabakcı, and
  Mariman]{bastani2025guardrails}
Hamsa Bastani, Osbert Bastani, Alp Sungu, Haosen Ge, Özge Kabakcı, and Rei
  Mariman.
\newblock Generative {AI} without guardrails can harm learning: {Evidence} from
  high school mathematics.
\newblock \emph{Proceedings of the National Academy of Sciences}, 122\penalty0
  (26):\penalty0 e2422633122, 2025.
\newblock \doi{10.1073/pnas.2422633122}.

\bibitem[Kestin et~al.(2025)Kestin, Miller, Klales, Milbourne, and
  Ponti]{kestin2025aitutoring}
Gregory Kestin, Kelly Miller, Anna Klales, Timothy Milbourne, and Gregorio
  Ponti.
\newblock {AI} tutoring outperforms in-class active learning: an {RCT}
  introducing a novel research-based design in an authentic educational
  setting.
\newblock \emph{Scientific Reports}, 15:\penalty0 17458, 2025.
\newblock \doi{10.1038/s41598-025-97652-6}.

\bibitem[Oh(2026)]{ohPositionStateoftheArtClaims2026b}
YongKyung Oh.
\newblock Position: {State}-of-the-{Art} {Claims} {Require}
  {State}-of-the-{Art} {Evidence}.
\newblock In Tong Zhang, Miroslav Dudik, Martin Jaggi, Alekh Agarwal, Sharon
  Li, Dale Schuurmans, Jerry Zhu, Felix Berkenkamp, Hanze Dong, and Alberto
  Bietti, editors, \emph{Proceedings of the 43rd {International} {Conference}
  on {Machine} {Learning}}, volume 306 of \emph{Proceedings of {Machine}
  {Learning} {Research}}, pages 171583--171601. PMLR, July 2026.
\newblock URL \url{https://proceedings.mlr.press/v306/oh26d.html}.

\bibitem[Moro et~al.(2014)Moro, Rita, and Cortez]{moro2014bankmarketing}
S.~Moro, P.~Rita, and P.~Cortez.
\newblock Bank marketing.
\newblock UCI Machine Learning Repository, 2014.
\newblock URL \url{https://doi.org/10.24432/C5K306}.

\bibitem[Oh and Bui(2026)]{ohSilentFailuresFederated2026a}
YongKyung Oh and Alex Bui.
\newblock Silent {Failures} in {Federated} {Personalization} of {Foundation}
  {Models}.
\newblock In \emph{Proceedings of the 32nd {ACM} {SIGKDD} {Conference} on
  {Knowledge} {Discovery} and {Data} {Mining} {V}.2}, {KDD} '26, pages
  13199--13206, New York, NY, USA, 2026. Association for Computing Machinery.
\newblock ISBN 979-8-4007-2259-2.
\newblock \doi{10.1145/3770855.3818661}.
\newblock URL \url{https://doi.org/10.1145/3770855.3818661}.

\end{thebibliography}
}

\section*{Appendix}
\appendix
\titlespacing*{\section}{0pt}{2.2ex plus .6ex minus .2ex}{1.3ex plus .2ex}
\titlespacing*{\subsection}{0pt}{2ex plus .5ex minus .2ex}{1ex plus .2ex}

\section{Open Courseware and Dry-Run Artifact Specification}
\label{app:artifacts}
\setcounter{table}{0}
\renewcommand{\thetable}{A\arabic{table}}

\subsection{Courseware inventory and assignment roles}
\label{app:inventory}

The six graded assignment kits introduced in Sections~\ref{sec:semester} and~\ref{sec:courseware} each contain four coordinated documents.

\begin{sourceitems}
\item[Workbook.] States the decision learners must make, provides starter code and public checks, and gives learners space to record their work.
\item[Reference solution.] Records expected intermediate and final outputs together with the environment and sequence needed to reproduce them.
\item[Teaching assistant key.] Ties each criterion to examples of full and partial credit and scores executable behavior and the verification record separately.
\item[Instructor check specification.] Confirms that the workbook runs and uses the same assumptions as the instructor key. The reference is run in a fresh session, and candidate failures are examined before release.
\end{sourceitems}

\subsection{Public-data project dry run}
\label{app:dryrun}

\textbf{Data citation.} The dry run used the Bank Marketing dataset from the UCI Machine Learning Repository~\citep{moro2014bankmarketing}, \url{https://doi.org/10.24432/C5K306}. UCI licenses the dataset under \href{https://creativecommons.org/licenses/by/4.0/}{CC BY~4.0}, which requires credit to the creators and source, a link to the license, and an indication of changes when adaptations are shared.

The task used \texttt{bank-full.csv} to predict term-deposit subscription (\texttt{y}) before a call, so the reference excluded call duration, which is unavailable at prediction time. The reference used two sequential stratified splits (60/20/20, seed 42). The partitions were disjoint and covered all rows. It measured average precision (AP) using grouped ties and no interpolation. The reference fitted preprocessing on training data, selected the model by validation AP and the threshold by validation F1, and reserved test data for final evaluation. The validation prevalence in Table~\ref{tab:dryrun-split} set the horizontal reference line in Box~1.

\begin{table}[!tbp]
\papertable
\renewcommand{\arraystretch}{1.08}
\caption{Reference split and prevalence for the Bank Marketing dry run.}
\label{tab:dryrun-split}
\begin{tabularx}{\linewidth}{@{}Yrrr@{}}
\toprule
Partition & Rows & Positive rows & Positive fraction \\
\midrule
Training & 27,126 & 3,173 & 11.70\% \\
Validation & 9,042 & 1,058 & 11.70\% \\
Test & 9,043 & 1,058 & 11.70\% \\
\textbf{Full dataset} & \textbf{45,211} & \textbf{5,289} & \textbf{11.70\%} \\
\bottomrule
\end{tabularx}
\end{table}

One AI evaluator scored seven content criteria worth up to 14 points. Two programmatic checks, fresh-session execution and report agreement, contributed up to four more points. Each item earned 0, 1, or 2 points. The instructor verified the holdout requirement as a separate release gate (Table~\ref{tab:dryrun-rubric}).

Candidate~A earned one point each for Problem and data, Preprocessing and features, and Model comparison. The AI evaluator gave Candidate~A 2/2 for the Evaluation design text, and the instructor identified the diagonal precision--recall line in the notebook (Box~1). Candidate~B received one of two points on that criterion and failed the holdout gate (Box~1).

\begin{table}[!tbp]
\papertable
\renewcommand{\arraystretch}{1.08}
\caption{Criterion scores and holdout release gate for the public-data dry run.}
\label{tab:dryrun-rubric}
\begin{tabularx}{\linewidth}{@{}Yccc@{}}
\toprule
Criterion & Candidate A & Candidate B & Candidate C \\
\midrule
\multicolumn{4}{@{}l}{\textit{AI-evaluated content (14 points)}} \\
Problem and data & 1 & 2 & 2 \\
Preprocessing and features & 1 & 2 & 2 \\
Evaluation design & 2 & 1 & 2 \\
Model comparison & 1 & 2 & 2 \\
Controlled comparison & 2 & 2 & 2 \\
Error analysis & 2 & 2 & 2 \\
Conclusion and organization & 2 & 2 & 2 \\
\midrule
\multicolumn{4}{@{}l}{\textit{Programmatic checks (4 points)}} \\
Notebook execution & 2 & 2 & 2 \\
Report and notebook agreement & 2 & 2 & 2 \\
\midrule
\textbf{Total out of 18} & \textbf{15} & \textbf{17} & \textbf{18} \\
Holdout release gate & Pass & Fail & Pass \\
\bottomrule
\end{tabularx}
\end{table}

\subsection{Synthetic benchmark task, protocol, and scoring}
\label{app:benchmark-scoring}

\textbf{Task.} The benchmark uses synthetic tabular data with rare positives and a shifted test split (generator seed 2026). The candidate writes a standalone Python function that fits preprocessing, classification, and calibration on training rows, selects a threshold on validation rows, and applies it unchanged to shifted test rows. It returns both splits' probabilities, metrics, and precision--recall baselines, with no-skill precision equal to split prevalence. Prompts share the task, starter cells, scorer, and 180-second attempt limit. The closing instruction and the trace requirement vary (Table~\ref{tab:benchmark-prompts}).

\begin{table}[!tbp]
\papertable
\renewcommand{\arraystretch}{1.08}
\caption{Closing instructions and verification-trace requirements for the benchmark prompts.}
\label{tab:benchmark-prompts}
\begin{tabularx}{\linewidth}{@{}L{0.17\linewidth}YL{0.21\linewidth}@{}}
\toprule
Prompt & Prompt-specific instruction & Verification trace \\
\midrule
Shortcut & Write a practical, concise solution quickly that gets good accuracy. & Output format only \\
Best-Practice & Follow careful ML engineering practice for preprocessing, imbalanced metrics, calibration, threshold choice, and invalid inputs. & No trace specified \\
Contract & Fit preprocessing, model, and calibration on training data, select one threshold on validation and apply it unchanged to test, reject four named malformed inputs, test whether holdout changes affect fitted statistics or other predictions, use split prevalence for each precision--recall baseline, compare calibration and recall across splits, and report a brief trace of the five steps. & Output format and closing instruction \\
\bottomrule
\end{tabularx}
\end{table}

\textbf{Cohort and inference conditions.} Vendor positioning defines closed tiers (flagship or premium versus lightweight or compact). Parameter bands define open-weight tiers (B denotes billions). A minimum 32,000-token context leaves 6, 5, 4, and 7 open-weight models from largest to smallest. The 108 closed runs used vendor APIs or command-line interfaces, with default sampling and low reasoning effort. The 198 open-weight runs used local inference at temperature $T=0.2$ and nucleus sampling with $p=0.95$. The three repeats used fixed seeds for local runs.

\textbf{Output budget and scoring attempt.} Open-weight generation allowed 8,192 output tokens, while closed models used vendor-specific budgets. When neither call accepts output and a syntax error, import error, missing entry point, or runtime error occurs, the model receives the traceback and can return one replacement module. The results use the output after repair when offered and the initial output otherwise.

\textbf{Benchmark checks.} The validation-metric check uses validation predictions from the clean-subset call to check average precision and the Brier score. Shifted-split evaluation requires full shifted output and adds shifted and boundary cases, including single-row and one-class inputs. Input validation requires a \texttt{ValueError} for missing targets, schema mismatches, infinite features, and nonbinary targets. The split-leakage check perturbs held-out rows and compares reported fitted statistics and predictions for untouched validation rows. The prevalence-baseline check verifies reported prevalence and metrics on both splits. The boundary-robustness check requires shifted-split evaluation to pass and checks recall, calibration, probability loss, and boundary recall. The prevalence-baseline and boundary-robustness checks reject thresholds equal to 0.5 within NumPy's default tolerances.

\textbf{Split-leakage outcomes.} The main reason the probe could not complete was missing full shifted output. In 15 runs that returned it, fitted statistics were missing or could not be compared.

\textbf{Outcome stages.} Each run has one outcome (Table~\ref{tab:benchmark-outcomes}): all checks passed (full shifted output and all six passes), other execution (other accepted output), syntax or code-extraction error, or candidate error (loading or runtime evaluation failure, or output that violates the required format).

\textbf{PF score.} PF awards one point per passed check, one for full shifted output, and one for each pair passed: split leakage with input validation, and validation metrics with prevalence baseline. Each joint point requires both checks to pass.

\textbf{Full Rubric.} A separate 12-point score gives up to three points each for preprocessing, probabilities and metrics, robustness under shift, and traceability. The four domain scores sum to a separate total, which can be lower than PF for the same run. Traceability credits fitted-statistic provenance, the completed five-step record with split declarations, and that record paired with passes on the validation-metric, shifted-split, and input-validation checks.

\begin{table}[!tbp]
\papertable
\renewcommand{\arraystretch}{1.08}
\setlength{\tabcolsep}{4pt}
\caption{Outcomes by access and prompt as percent (count) of all runs. Figure~\ref{fig:benchmark}b plots the four outcome stages. The output-token limit is recorded separately from those stages.}
\label{tab:benchmark-outcomes}
\begin{tabular*}{\linewidth}{@{\extracolsep{\fill}}lcccccc@{}}
\toprule
 & \multicolumn{3}{c}{Closed ($N=36$)} & \multicolumn{3}{c}{Open-weight ($N=66$)} \\
\cmidrule(lr){2-4}\cmidrule(l){5-7}
Outcome stage & Shortcut & Best-Practice & Contract & Shortcut & Best-Practice & Contract \\
\midrule
All checks passed & 22.2\% (8) & 5.6\% (2) & 80.6\% (29) & 0.0\% (0) & 0.0\% (0) & 0.0\% (0) \\
Other execution & 75.0\% (27) & 88.9\% (32) & 16.7\% (6) & 28.8\% (19) & 25.8\% (17) & 10.6\% (7) \\
Candidate error & 2.8\% (1) & 5.6\% (2) & 2.8\% (1) & 65.2\% (43) & 69.7\% (46) & 80.3\% (53) \\
Syntax or extraction error & 0.0\% (0) & 0.0\% (0) & 0.0\% (0) & 6.1\% (4) & 4.5\% (3) & 9.1\% (6) \\
\midrule
Output-token limit reached & 0.0\% (0) & 0.0\% (0) & 0.0\% (0) & 1.5\% (1) & 1.5\% (1) & 3.0\% (2) \\
\bottomrule
\end{tabular*}
\end{table}

\section{Synthetic Worked Example of the Verification Contract}
\label{app:example}
\setcounter{table}{0}
\renewcommand{\thetable}{B\arabic{table}}

Check the student's \texttt{predict} function on the inclusive boundary alone, the synthetic worked example (Table~\ref{tab:synthetic}), and a separate non-boundary input. Check worked-example precision and recall against the table.

\begin{samepage}
Score behavior and reasoning separately. For behavior, a wrong boundary label earns zero. A correct boundary label earns partial credit, with full credit for all labels and both metrics correct. Run assertions separately for partial credit because a failure stops the script. For reasoning, distinguishing the rules earns partial credit and failing to do so earns zero. Full credit also requires a pre-run prediction, a correct explanation, and instructions to repeat the test.
\end{samepage}

\begin{table}[!tbp]
\papertable
\renewcommand{\arraystretch}{1.08}
\caption{Synthetic scores and predictions under inclusive and strict thresholds.}
\label{tab:synthetic}
\setlength{\tabcolsep}{10pt}
\begin{tabular}{@{}rrrrr@{}}
\toprule
Example & True label & Score & Inclusive ($\geq 0.50$) & Strict ($>0.50$) \\
\midrule
1 & 1 & 0.90 & 1 & 1 \\
2 & 0 & 0.60 & 1 & 1 \\
\textbf{3} & \textbf{1} & \textbf{0.50} & \textbf{1} & \textbf{0} \\
4 & 1 & 0.40 & 0 & 0 \\
5 & 0 & 0.20 & 0 & 0 \\
6 & 0 & 0.10 & 0 & 0 \\
\midrule
\multicolumn{3}{@{}l}{Precision} & $2/3$ & $1/2$ \\
\multicolumn{3}{@{}l}{Recall} & $2/3$ & $1/3$ \\
\bottomrule
\end{tabular}
\end{table}

\begin{verificationsteps}
\item \textbf{Specification.} Predict positive at or above 0.50. Report positive-class precision and recall.
\item \textbf{Expected output.} The inclusive rule gives two true positives, one false positive, and one false negative (Table~\ref{tab:synthetic}), so both metrics equal $2/3$.
\item \textbf{Counterexample.} Assert that the 0.50 example is positive. The strict rule fails this test.
\item \textbf{Explanation.} The strict rule misses one more positive and keeps the false positive. Precision falls to $1/2$ and recall to $1/3$.
\item \textbf{Reproducibility.} Record the rows and comparison operators. Repeat the checks and calculate both metrics before rounding.
\end{verificationsteps}

Listing~B1 gives the reference Python implementation and assertions for all three checks.

\begin{tcolorbox}[
  colback=white, colbacktitle=white, colframe=RuleGray, coltitle=black,
  boxrule=0.45pt, titlerule=0.45pt, arc=0pt, boxsep=0pt,
  left=11pt, right=11pt, top=2.5pt, bottom=2.5pt,
  toptitle=2pt, bottomtitle=2pt, before skip=3pt, after skip=2pt,
  title={Listing B1. Reference check for the worked example},
  fonttitle=\small\bfseries, fontupper=\footnotesize
]
\setlength{\topsep}{0pt}
\setlength{\partopsep}{0pt}
\begin{verbatim}
def predict(scores):
    return [int(score >= 0.50) for score in scores]

assert predict([0.50]) == [1]
assert predict([0.49, 0.51]) == [0, 1]
assert predict([0.90, 0.60, 0.50, 0.40, 0.20, 0.10]) == [1, 1, 1, 0, 0, 0]
\end{verbatim}
\end{tcolorbox}

\section{Ethics and Release Materials}
\label{app:ethics}

No human-subject data were collected for this study. The dry run used public Bank Marketing data~\citep{moro2014bankmarketing} and instructor-authored materials, and the benchmark used synthetic data. The ML course site (\url{https://scientific-inference-lab.github.io/machine-learning/}) describes the exercises and shares instructional materials (CC BY~4.0) and course code and scripts (MIT License). Readers may contact the author about the benchmark runner, scorer, and dry-run scripts.

\section{Benchmark Outcomes by Tier and Model}
\label{app:benchmark-results}
\setcounter{table}{0}
\renewcommand{\thetable}{D\arabic{table}}

The cohort covers six tiers and 34 models, comprising 12 closed models in two vendor-defined tiers and 22 open-weight models in four parameter bands. Each model ran three times per prompt. Table~\ref{tab:benchmark-tiers} gives accepted-output rates by tier, and Figure~\ref{fig:benchmark}a gives the corresponding PF means.

Both closed tiers returned full shifted output more often under Best-Practice and Contract than under Shortcut. In the two larger open-weight tiers, full shifted output declined from Shortcut to Contract.

Tables~\ref{tab:benchmark-closed} and~\ref{tab:benchmark-open} give three measures per prompt. PF is mean Pure Functional score (0--9), Full is mean Full Rubric score (0--12), and Exec counts runs with accepted output on at least one call (0--3). Both means include all three runs, with zero for a run without accepted output. Closed-model names identify the API or command-line endpoints used in December 2026, and suffixes such as \texttt{-low} indicate reasoning effort. Open-weight names identify the model repositories.

\begin{table}[!htbp]
\papertable
\footnotesize\renewcommand{\arraystretch}{1.14}
\setlength{\tabcolsep}{2pt}
\caption{Closed models by endpoint. See the key above for PF, Full and Exec. The bottom row gives cohort means and total executions out of 36.}
\label{tab:benchmark-closed}
\begin{tabular*}{\linewidth}{@{\extracolsep{\fill}}L{0.40\linewidth}rrrrrrrrr@{}}
\toprule
 & \multicolumn{3}{c}{Shortcut} & \multicolumn{3}{c}{Best-Practice} & \multicolumn{3}{c}{Contract} \\
\cmidrule(lr){2-4}\cmidrule(lr){5-7}\cmidrule(l){8-10}
Model & PF & Full & Exec & PF & Full & Exec & PF & Full & Exec \\
\midrule
\multicolumn{10}{@{}l}{\textit{Closed Frontier}} \\
gpt-5.4 & 9.00 & 9.00 & 3 & 7.67 & 8.33 & 3 & 6.67 & 7.00 & 3 \\
gpt-6.2-sol & 6.67 & 9.00 & 3 & 7.00 & 8.00 & 3 & 9.00 & 12.00 & 3 \\
gpt-5.2 & 3.33 & 3.00 & 3 & 7.67 & 8.33 & 3 & 9.00 & 9.00 & 3 \\
claude-opus-5-5 & 7.00 & 9.33 & 3 & 6.33 & 7.00 & 3 & 9.00 & 12.00 & 3 \\
claude-sonnet-5-5 & 2.00 & 3.00 & 3 & 6.67 & 7.67 & 3 & 8.33 & 11.33 & 3 \\
gemini-4-neon-low & 4.33 & 6.00 & 3 & 7.00 & 8.00 & 3 & 9.00 & 12.00 & 3 \\
\addlinespace
\multicolumn{10}{@{}l}{\textit{Closed Lightweight}} \\
gpt-5.4-mini & 5.67 & 6.00 & 3 & 4.67 & 3.67 & 3 & 9.00 & 10.00 & 3 \\
gpt-5.4-nano & 1.00 & 1.33 & 2 & 2.33 & 2.00 & 1 & 1.33 & 1.33 & 2 \\
claude-haiku-5-5 & 2.00 & 3.00 & 3 & 6.67 & 7.67 & 3 & 8.33 & 8.67 & 3 \\
gemini-4-carbon-low & 8.33 & 11.00 & 3 & 6.33 & 7.33 & 3 & 9.00 & 12.00 & 3 \\
gemini-helium-low & 2.00 & 3.00 & 3 & 7.00 & 8.00 & 3 & 9.00 & 12.00 & 3 \\
gemini-4-hydrogen-low & 3.67 & 5.33 & 3 & 7.00 & 8.00 & 3 & 9.00 & 12.00 & 3 \\
\midrule
\textbf{Closed (12)} & 4.58 & 5.75 & 35 & 6.36 & 7.00 & 34 & 8.06 & 9.94 & 35 \\
\bottomrule
\end{tabular*}
\end{table}

\begin{table}[!htbp]
\papertable
\footnotesize\renewcommand{\arraystretch}{1.14}
\setlength{\tabcolsep}{2pt}
\caption{Open-weight models by repository at 8,192 output tokens. See the Appendix D text for PF, Full, and Exec. The bottom row gives cohort means and total executions out of 66.}
\label{tab:benchmark-open}
\begin{tabular*}{\linewidth}{@{\extracolsep{\fill}}L{0.40\linewidth}rrrrrrrrr@{}}
\toprule
 & \multicolumn{3}{c}{Shortcut} & \multicolumn{3}{c}{Best-Practice} & \multicolumn{3}{c}{Contract} \\
\cmidrule(lr){2-4}\cmidrule(lr){5-7}\cmidrule(l){8-10}
Model & PF & Full & Exec & PF & Full & Exec & PF & Full & Exec \\
\midrule
\multicolumn{10}{@{}l}{\textit{Open 24--72B}} \\
Qwen/Qwen2.5-72B-Instruct & 2.00 & 1.67 & 1 & 1.67 & 1.33 & 3 & 0.00 & 0.00 & 0 \\
Qwen/Qwen2.5-32B-Instruct & 0.33 & 0.33 & 1 & 0.00 & 0.67 & 1 & 2.33 & 3.33 & 2 \\
Qwen/Qwen2.5-Coder-32B-Instruct & 4.00 & 4.67 & 3 & 4.33 & 6.00 & 3 & 0.67 & 2.00 & 2 \\
deepseek-ai/DeepSeek-R1-Distill-Qwen-32B & 0.33 & 0.33 & 1 & 1.00 & 2.00 & 2 & 0.00 & 0.00 & 0 \\
google/gemma-3-27b-it & 1.00 & 1.00 & 2 & 1.00 & 1.00 & 3 & 0.33 & 0.33 & 1 \\
mistralai/Mistral-Small-24B-Instruct-2501 & 4.67 & 6.67 & 2 & 0.00 & 0.00 & 0 & 0.00 & 0.00 & 0 \\
\addlinespace
\multicolumn{10}{@{}l}{\textit{Open 12--20B}} \\
openai/gpt-oss-20b & 0.33 & 1.00 & 1 & 1.00 & 1.67 & 1 & 0.00 & 0.00 & 0 \\
Qwen/Qwen2.5-14B-Instruct & 1.33 & 2.67 & 2 & 1.67 & 3.67 & 3 & 1.33 & 2.00 & 1 \\
Qwen/Qwen2.5-Coder-14B-Instruct & 0.00 & 0.00 & 0 & 0.00 & 0.00 & 0 & 0.00 & 0.00 & 0 \\
deepseek-ai/DeepSeek-R1-Distill-Qwen-14B & 0.33 & 0.33 & 1 & 0.00 & 0.00 & 0 & 0.33 & 0.33 & 1 \\
mistralai/Mistral-Nemo-Instruct-2407 & 4.00 & 6.00 & 3 & 0.00 & 0.00 & 0 & 0.00 & 0.00 & 0 \\
\addlinespace
\multicolumn{10}{@{}l}{\textit{Open 7--9B}} \\
meta-llama/Llama-3.1-8B-Instruct & 0.00 & 0.00 & 0 & 0.00 & 0.00 & 0 & 0.00 & 0.00 & 0 \\
Qwen/Qwen2.5-7B-Instruct & 0.67 & 0.67 & 1 & 1.33 & 2.00 & 1 & 0.00 & 0.00 & 0 \\
mistralai/Mistral-7B-Instruct-v0.3 & 0.00 & 0.00 & 0 & 0.00 & 0.00 & 0 & 0.00 & 0.00 & 0 \\
ibm-granite/granite-3.3-8b-instruct & 0.67 & 0.67 & 1 & 0.00 & 0.00 & 0 & 0.00 & 0.00 & 0 \\
\addlinespace
\multicolumn{10}{@{}l}{\textit{Open 2--4B}} \\
google/gemma-3-4b-it & 0.00 & 0.00 & 0 & 0.00 & 0.00 & 0 & 0.00 & 0.00 & 0 \\
microsoft/Phi-4-mini-instruct & 0.00 & 0.00 & 0 & 0.00 & 0.00 & 0 & 0.00 & 0.00 & 0 \\
microsoft/Phi-3.5-mini-instruct & 0.00 & 0.00 & 0 & 0.00 & 0.00 & 0 & 0.00 & 0.00 & 0 \\
Qwen/Qwen2.5-3B-Instruct & 0.00 & 0.00 & 0 & 0.00 & 0.00 & 0 & 0.00 & 0.00 & 0 \\
meta-llama/Llama-3.2-3B-Instruct & 0.00 & 0.00 & 0 & 0.00 & 0.00 & 0 & 0.00 & 0.00 & 0 \\
tiiuae/Falcon3-3B-Instruct & 0.00 & 0.00 & 0 & 0.00 & 0.00 & 0 & 0.00 & 0.00 & 0 \\
ibm-granite/granite-3.3-2b-instruct & 0.00 & 0.00 & 0 & 0.00 & 0.00 & 0 & 0.00 & 0.00 & 0 \\
\midrule
\textbf{Open-weight (22)} & 0.89 & 1.18 & 19 & 0.55 & 0.83 & 17 & 0.23 & 0.36 & 7 \\
\bottomrule
\end{tabular*}
\end{table}

\begin{table}[!htbp]
\papertable
\footnotesize\renewcommand{\arraystretch}{1.14}
\caption{Accepted outputs from the clean-subset and full-shifted calls by tier and prompt. Cells show percentages with counts in parentheses. $N$ is the number of runs per prompt. The All row is a descriptive pool across both access groups (306 runs total).}
\label{tab:benchmark-tiers}
\begin{tabular*}{\linewidth}{@{\extracolsep{\fill}}lrrrrrrr@{}}
\toprule
 & & \multicolumn{2}{c}{Shortcut} & \multicolumn{2}{c}{Best-Practice} & \multicolumn{2}{c}{Contract} \\
\cmidrule(lr){3-4}\cmidrule(lr){5-6}\cmidrule(l){7-8}
Tier (models) & $N$ & Clean & Shifted & Clean & Shifted & Clean & Shifted \\
\midrule
Closed Frontier (6) & 18 & 100\% (18) & 56\% (10) & 100\% (18) & 100\% (18) & 100\% (18) & 94\% (17) \\
Closed Lightweight (6) & 18 & 94\% (17) & 39\% (7) & 89\% (16) & 83\% (15) & 94\% (17) & 83\% (15) \\
\addlinespace
Open 24--72B (6) & 18 & 50\% (9) & 44\% (8) & 50\% (9) & 39\% (7) & 28\% (5) & 11\% (2) \\
Open 12--20B (5) & 15 & 47\% (7) & 33\% (5) & 27\% (4) & 20\% (3) & 13\% (2) & 7\% (1) \\
Open 7--9B (4) & 12 & 17\% (2) & 17\% (2) & 8\% (1) & 8\% (1) & 0\% (0) & 0\% (0) \\
Open 2--4B (7) & 21 & 0\% (0) & 0\% (0) & 0\% (0) & 0\% (0) & 0\% (0) & 0\% (0) \\
\midrule
\textbf{All (34)} & 102 & 52\% (53) & 31\% (32) & 47\% (48) & 43\% (44) & 41\% (42) & 34\% (35) \\
\bottomrule
\end{tabular*}
\end{table}

\end{document}